\documentclass[10pt,amssymb,superscriptaddress,prl,twocolumn,letterpaper]{revtex4-2}

\usepackage{graphicx}
\usepackage{dcolumn}
\usepackage{bm}
\usepackage{amsmath,amssymb}
\usepackage{titlesec}
\usepackage[utf8]{inputenc}
\usepackage{hyperref}
\usepackage{textcomp}
\usepackage{verbatim}
\usepackage{float}

\makeatletter
\renewcommand{\@caption@fignum@sep}{\space}
\makeatother
\titleformat{\section}[block]{\normalfont\bfseries\large}{\thesection}{1em}{}
\titlespacing*{\section}{0pt}{\baselineskip}{0.5\baselineskip}

\titleformat{\subsection}[block]{\normalfont\bfseries\small}{\thesubsection}{1em}{}
\titlespacing*{\subsection}{0pt}{\baselineskip}{0.5\baselineskip}

\hypersetup{
 colorlinks=true,
 linkcolor=blue,
 filecolor=blue,
 urlcolor=blue,
 citecolor=blue,
}

\begin{document}

\title{Photonic Chiral Valley Bulk Cavity}

\author{Huichang Li}
\thanks{These authors contributed equally to this work.}
\affiliation{State Key Laboratory of Optical Fiber and Cable Manufacturing Technology, Department of Electronic and Electrical Engineering, Guangdong Key Laboratory of Integrated Optoelectronics Intellisense, Southern University of Science and Technology, Shenzhen 518055, China}

\author{Ziyao Wang}
\thanks{These authors contributed equally to this work.}
\affiliation{State Key Laboratory of Optical Fiber and Cable Manufacturing Technology, Department of Electronic and Electrical Engineering, Guangdong Key Laboratory of Integrated Optoelectronics Intellisense, Southern University of Science and Technology, Shenzhen 518055, China}

\author{Zhengting Wu}
\thanks{These authors contributed equally to this work.}
\affiliation{State Key Laboratory of Optical Fiber and Cable Manufacturing Technology, Department of Electronic and Electrical Engineering, Guangdong Key Laboratory of Integrated Optoelectronics Intellisense, Southern University of Science and Technology, Shenzhen 518055, China}

\author{Jing Li}
\thanks{These authors contributed equally to this work.}
\affiliation{School of Science and Engineering, The Chinese University of Hong Kong (Shenzhen), Longgang, Shenzhen, Guangdong, 518172, China}

\author{Han-Rong Xia}
\affiliation{State Key Laboratory of Optical Fiber and Cable Manufacturing Technology, Department of Electronic and Electrical Engineering, Guangdong Key Laboratory of Integrated Optoelectronics Intellisense, Southern University of Science and Technology, Shenzhen 518055, China}

\author{Xiang Xi}
\affiliation{School of Electrical Engineering and Intelligentization, Dongguan University of Technology, Dongguan, 523808, China}

\author{Yan Meng}
\affiliation{Marine Science and Technology Domain, Beijing Institute of Technology, Zhuhai 519088, China}

\author{Bei Yan}
\affiliation{Hubei Province Key Laboratory of Systems Science in Metallurgical Process, and School of Physics and Mechanics, Wuhan University of Science and Technology, Wuhan 430081, China}

\author{Jingming Chen}
\affiliation{State Key Laboratory of Optical Fiber and Cable Manufacturing Technology, Department of Electronic and Electrical Engineering, Guangdong Key Laboratory of Integrated Optoelectronics Intellisense, Southern University of Science and Technology, Shenzhen 518055, China}

\author{Biye Xie}
\email{xiebiye@cuhk.edu.cn}
\affiliation{School of Science and Engineering, The Chinese University of Hong Kong (Shenzhen), Longgang, Shenzhen, Guangdong, 518172, China}

\author{Zhen Gao}
\email{gaoz@sustech.edu.cn}
\affiliation{State Key Laboratory of Optical Fiber and Cable Manufacturing Technology, Department of Electronic and Electrical Engineering, Guangdong Key Laboratory of Integrated Optoelectronics Intellisense, Southern University of Science and Technology, Shenzhen 518055, China}

\date{\today}

\begin{abstract}
The valley degree of freedom offers an additional dimension for
controlling light in photonic systems. However, preserving valley
polarization in two-dimensional bulk cavities remains challenging: tight
spatial confinement broadens the wave-vector distribution of the mode
envelope, while cavity boundaries can couple inequivalent valleys. Here,
we theoretically and experimentally demonstrate a photonic chiral valley
bulk cavity that supports spatially extended, valley-polarized chiral
resonances. Our design combines a bulk region hosting gapless valley
Dirac cones with a surrounding cladding that breaks time-reversal
symmetry. The extended bulk-mode envelopes limit momentum broadening
around each valley, while the cladding provides confinement and lifts
the relevant modal degeneracies. Together, these features enable
discrete bulk resonances with weak intervalley hybridization and
spectrally distinguishable valley and chiral character. Exploiting the
resulting frequency--valley--chirality locking, we experimentally
demonstrate a nonreciprocal demultiplexer driven by a point source that
routes signals associated with different valleys and frequencies into
separate waveguides. Our results establish a route to incorporating
valley-selective chiral dynamics into spatially extended two-dimensional
photonic cavity modes, with potential applications in large-area vortex
lasing, chiral light--matter interactions, and integrated photonic
routing.

\par\vspace{0.4em}
\end{abstract}

\maketitle

\section{Introduction}

Topological photonics has fundamentally reshaped our ability to control
light\cite{ref1,ref2,ref3,ref4,ref5,ref6,ref7}. Among the various topological photonic
phases, valley photonics\cite{ref8,ref9,ref10,ref11,ref12,ref13,ref14,ref15,ref16,ref17,ref18,ref19,ref20,ref21,ref22,ref23,ref24,ref25,ref26,ref27,ref28,ref29}---which exploits the
valley degree of freedom (DoF)---has distinguished itself as a versatile
platform for developing next-generation topological photonic devices.
However, the preservation of time-reversal symmetry (TRS) dictates that
valley-polarized topological states can propagate in both directions,
and the backscattering can induce valley flipping and intervalley
scattering\cite{ref13,ref16,ref23,ref30,ref31,ref32,ref33,ref34,ref35,ref36,ref37,ref38}, rendering them susceptible
to defects and obstacles in the photonic structure. To suppress
backscattering and achieve robust one-way valley transport, recent
breakthroughs have integrated TRS breaking (e.g., via magneto-optical
effects) into valley photonic systems\cite{ref28,ref39}. The
simultaneous breaking of parity-inversion and time-reversal symmetries
tightly binds the one-way energy flow to specific valleys, giving rise
to robust chiral valley edge states.

Despite the realization of nonreciprocal valley waveguides, advanced
integrated photonic devices---such as
multiplexers\cite{ref16,ref20,ref22,ref28},
filters\cite{ref8,ref11,ref18,ref19}, and
lasers\cite{ref9,ref13,ref25}---remain critically dependent on
resonant cavities. However, isolating pure valley states within a finite
cavity presents a fundamental contradiction. In conventional cavity
designs\cite{ref13,ref40}, strong spatial confinement inevitably
leads to severe momentum broadening, whereas the introduction of
geometric boundaries or interfaces breaks translational symmetry and
induces scattering. This momentum broadening and boundary scattering
violently mixes the K and K' valleys, erasing the sharp valley
distinction and degrading---or even entirely destroying---the pristine
valley polarization of the resonant modes. Consequently, achieving a
cavity that isolates distinct nonreciprocal valley states into discrete,
nondegenerate resonant frequencies, without compromising their valley
purity, remains a formidable challenge. A promising strategy to
circumvent this issue is to exploit large-area Dirac modes derived from
linear-degeneracy Dirac points\cite{ref41,ref42,ref43,ref44,ref45,ref46}, whose extended
spatial profiles naturally correspond to sharply defined momenta, K or
K'. By subsequently breaking TRS, intervalley scattering between K and
K' can be effectively suppressed, thereby locking the large-area Dirac
modes to a single chiral valley.

\begin{figure*}[t]
\centering
\includegraphics[width=1.00\linewidth]{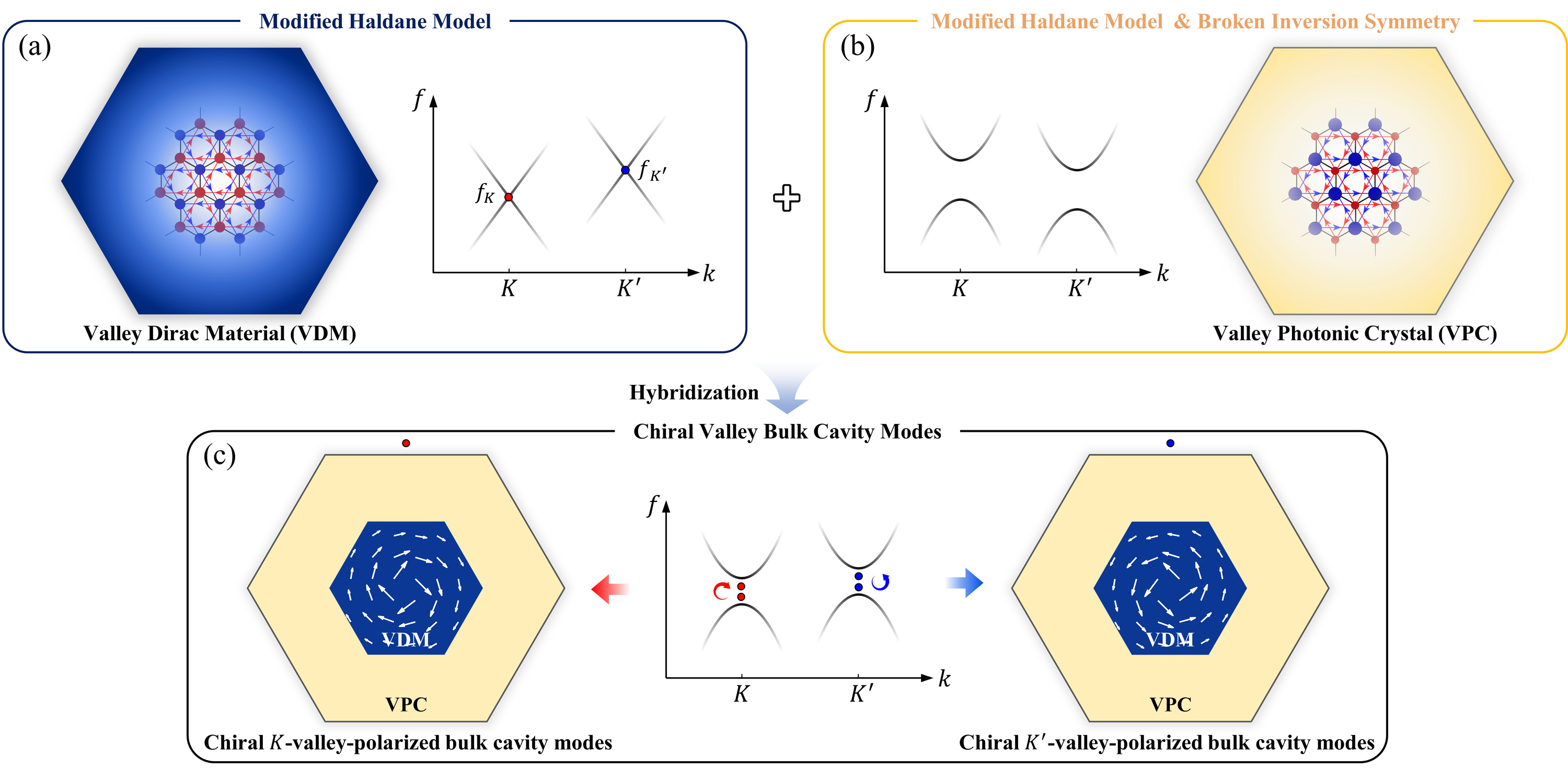}
\caption{\textbf{Physical mechanism of the PCVBC.} (a)
Schematic and band structure of the VDM governed by a modified Haldane
model (inset of left panel), exhibiting frequency-shifted,
valley-polarized Dirac points (red and blue dots). (b) Schematic and
band structure of the VPC governed by a modified Haldane model with
broken inversion symmetry (inset of right panel), featuring two
frequency-shifted valley band gaps. (c) Schematic and eigenstate
spectrum of the PCVBC formed by embedding the VDM (blue region) within
the VPC (yellow region). The hybridization between VDM and VPC lifts the
degeneracy of the valley Dirac modes, giving rise to two distinct pairs
of chiral valley bulk cavity modes in the band gaps (red and blue dots).}
\label{fig1}
\end{figure*}

Following this strategy, we theoretically and experimentally demonstrate
a new type of photonic chiral valley bulk cavity (PCVBC) that supports
large-area, chiral, valley-polarized bulk cavity modes in gyromagnetic
photonic crystals. Instead of relying on conventional spatial boundaries
or interfaces for confinement, our design exploits a macroscopic
topological hybridization mechanism. Specifically, we construct a
composite structure consisting of a gapless valley Dirac material (VDM)
core---governed by a modified Haldane model with broken TRS, which hosts
two frequency-shifted, valley-polarized Dirac points (Fig.~\ref{fig1}(a))---and a
valley photonic crystal (VPC) cladding governed by a modified Haldane
model in which parity-inversion and time-reversal symmetries are
simultaneously broken (Fig.~\ref{fig1}(b)). The outer VPC cladding, which
features two valley-dependent, frequency-shifted band gaps, acts as a
symmetry-breaking potential that lifts the degeneracy of the intravalley
(K or K') Dirac modes. This gives rise to non-degenerate, chiral,
valley-polarized bulk cavity modes that extend throughout the entire
inner VDM region within the band gap (Fig.~\ref{fig1}(c)). As a result, distinct
valleys (K and K') and their associated chiralities become rigidly
locked and separated in the frequency domain, substantially reducing the
intervalley mixing inherent to geometric confinement.

Using a microwave gyromagnetic photonic crystal, we directly observe
these chiral valley bulk cavity modes, confirming their valley
polarization and robustness against structural defects and shape
variations. Furthermore, we demonstrate a nonreciprocal topological
router by coupling the PCVBC to two chiral valley waveguides. Since the
valley states are now precisely mapped to distinct resonant frequencies,
we can selectively excite either the K or K' valley topological states
using a simple point source solely by tuning the excitation
frequency---eliminating the need for complex chiral sources (e.g.,
left-hand or right-hand circularly polarized excitation). This
capability enables frequency- and valley-selective routing with
nonreciprocity and minimal crosstalk. Our findings reveal a fundamental
mechanism that reconciles spatial confinement with momentum-space valley
purity, establishing a highly scalable foundation for future robust,
large-area valley-integrated photonics.

\section{Design of PCVBC in gyromagnetic photonic crystals}

\begin{figure*}[t]
\centering
\includegraphics[width=0.60\linewidth]{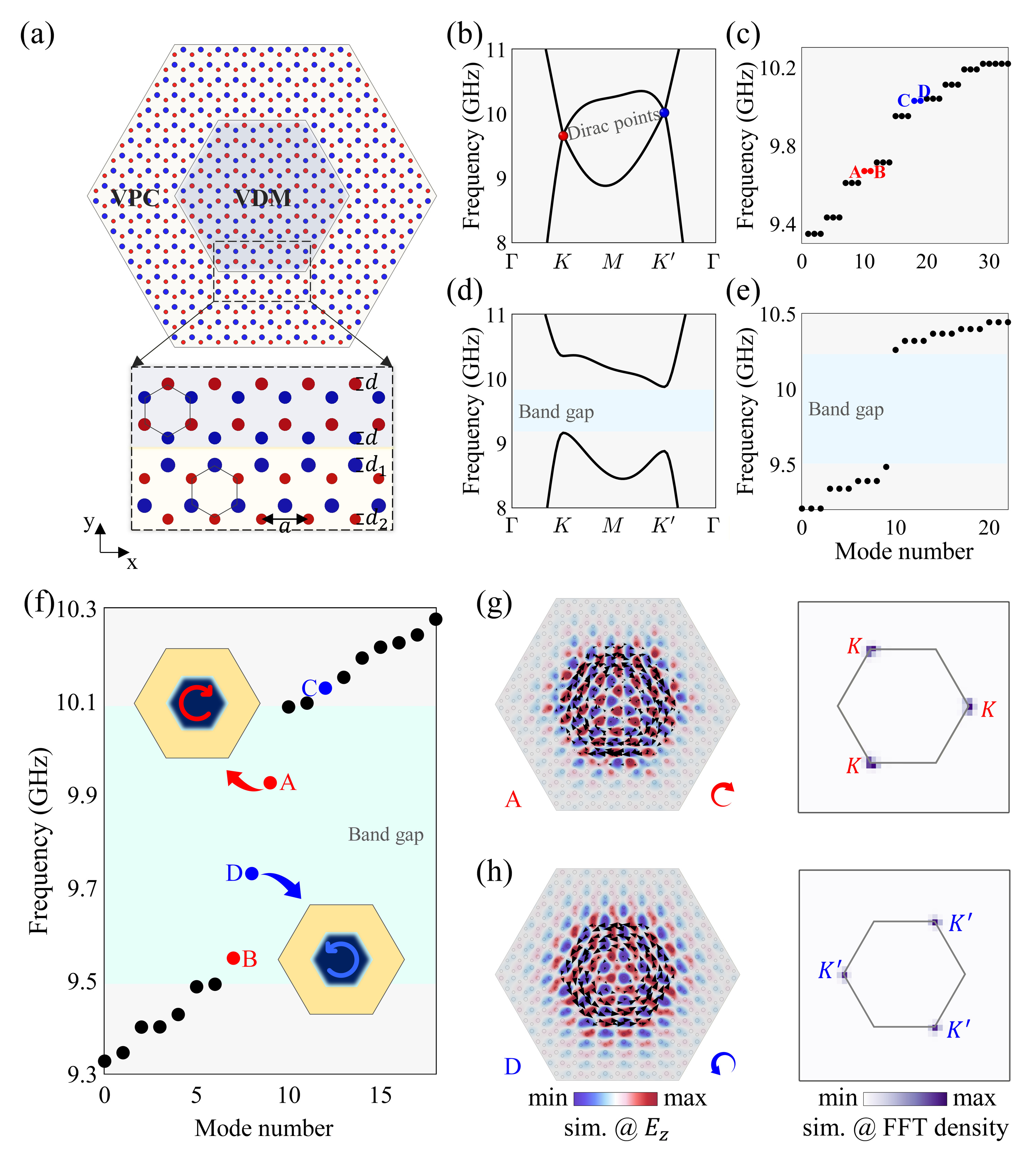}
\caption{\textbf{Design of PCVBC in gyromagnetic photonic
crystals.} (a) Schematic of the PCVBC (top view). The red and blue dots
denote YIG rods with opposite magnetization directions. The VDM core
(grey region) consists of YIG rods with a diameter of \(d\) = 3 mm. The
VPC cladding (white region) consists of YIG rods with diameters
\(d_{1}\) = 3.4 mm and \(d_{2}\) = 2.6 mm to break the inversion
symmetry. The lattice constant is \(a\) = 11 mm. (b) Bulk band structure
and (c) eigenstate spectrum of the VDM core. The red and blue spheres in
(b) represent two frequency-shifted Dirac points, and the red (AB) and
blue (CD) dots in (c) represent two pairs of degenerate K and K'
valley-polarized Dirac modes at different frequencies. (d) Bulk band
structure and (e) eigenstate spectrum of the VPC cladding. The cyan
region represents the band gap. (f) Eigenstate spectrum of the PCVBC.
Red and blue dots mark the K and K' valley-polarized chiral bulk modes,
respectively. (g-h) Simulated \(E_{z}\) field distributions (colormap),
Poynting vectors (black arrow), and the corresponding Fourier
intensities (right panel) of the A (g) and D (h) chiral valley bulk
cavity modes marked in (f).}
\label{fig2}
\end{figure*}

We now design the PCVBC in a microwave gyromagnetic photonic crystal. As
illustrated in Fig.~\ref{fig2}(a), the PCVBC consists of a VDM core (grey region)
and a VPC cladding (white region). The unit cell of the gyromagnetic
photonic crystals contains two yttrium iron garnet (YIG) rods (red and
blue dots) that have the same (different) radii in the core (cladding).
A single permanent magnet is positioned below each YIG rod to magnetize
it. By appropriately configuring the permanent magnets, the YIG rods on
the two sublattices are magnetized along the \(-z\) and \(+z\) directions,
respectively. The permanent magnets are coated with a highly conductive
material and can be treated as perfect electric conductors (PEC) in both
simulations and experiments. The relative permeability tensor of the
magnetized YIG rods has the form \[\mu = \begin{pmatrix}
\mu_{r} & i\kappa & 0 \\
 - i\kappa & \mu_{r} & 0 \\
0 & 0 & 1 \\
\end{pmatrix}\] where
\(\mu_{r} = 1 + \omega_{m}(\omega_{0} + i\alpha\omega)/(\left( \omega_{0} + i\alpha\omega \right)^{2} - \omega^{2})\),
\(\kappa = \omega_{m}\omega/(\left( \omega_{0} + i\alpha\omega \right)^{2} - \omega^{2})\),
\(\omega_{m} = \gamma\mu_{0}M_{s}\),
\(\omega_{0} = \gamma\mu_{0}H_{0}\), \({\mu_{0}H}_{0}\) is the external
magnetic field along the \(z\) direction.
\(\gamma = 1.76 \times 10^{11}\ s^{- 1}\ T^{- 1}\) is the gyromagnetic
ratio, \(\alpha = 0.0088\) is the damping coefficient, and \(\omega\) is
the operating frequency. The YIG rods exhibit a saturation magnetization
\(M_{s} = 1780\ \mathrm{Gauss}\). The relative permittivity
(\(\varepsilon_{r} = 12 + 0.003i\)) and permeability
(\(\mu_{r} \approx 1\)) remain nearly constant across the microwave
frequencies (see Note 1 of the Supplementary Material for details).

Figs.~\ref{fig2}(b) and \ref{fig2}(c) present the simulated gapless bulk band structure
and eigenstate spectrum of the VDM core, respectively, which reveal two
frequency-shifted, valley-polarized Dirac points (red and blue spheres
in Fig.~\ref{fig2}(b)) and two pairs of degenerate K-valley-polarized
(K'-valley-polarized) Dirac modes at 9.67 (10.03) GHz, corresponding to
the two red (blue) dots AB (CD). In contrast, the simulated bulk band
structure and eigenstate spectrum of the VPC cladding exhibit a complete
photonic band gap ranging from 9.48 GHz to 10.26 GHz (cyan region) due
to the inversion symmetry breaking, as shown in Figs.~\ref{fig2}(d)--\ref{fig2}(e).
Hybridization between the VDM core and the VPC cladding lifts the
degeneracy of the valley-polarized Dirac modes [red and blue dots in
Fig.~\ref{fig2}(c)] and generates four non-degenerate chiral valley bulk cavity
modes: the B mode at 9.55 GHz, the D mode at 9.73 GHz, the A mode at
9.93 GHz, and the C mode at 10.13 GHz, as shown in the eigenstate
spectrum of the PCVBC in Fig.~\ref{fig2}(f) (see Note 2 of the Supplementary
Material for details). Notably, the A (chiral K-valley bulk cavity mode)
and D (chiral K'-valley bulk cavity mode) modes lie within the photonic
band gap (cyan region) and are completely isolated from the bulk states
(black dots); we therefore focus on these two modes in the following
analysis. The simulated electric field distributions (colormap) and
Poynting vectors (black arrows) of the A and D modes are shown in the
left panels of Figs.~\ref{fig2}(g) and \ref{fig2}(h), respectively. Although tightly
confined by the cladding, both modes are delocalized throughout the
entire VDM core and circulate with opposite chirality. More
interestingly, after applying a Fourier transform to the electric field
distributions of the two modes, as presented in the right panels of
Figs.~\ref{fig2}(g) and \ref{fig2}(h), the resulting Fourier intensities indicate that the
two modes are locked to the K and K' valleys, respectively. Notably, the
valley polarization of the chiral valley bulk cavity modes is inherited
from the valley-polarized Dirac points of the VDM core, whereas their
chirality is governed by the Berry curvature of the corresponding valley
in the VPC cladding; the cladding thus acts as a topological potential
for the core modes (see Notes 3 and 4 of the Supplementary Material for
details). Consequently, the chirality of the chiral valley bulk cavity
modes can be tailored by engineering the Berry curvature of the outer
cladding (see the Supplementary Video 1 for details).

\section{Experimental demonstration of the PCVBC in a gyromagnetic
photonic crystal}

\begin{figure*}[t]
\centering
\includegraphics[width=0.90\linewidth]{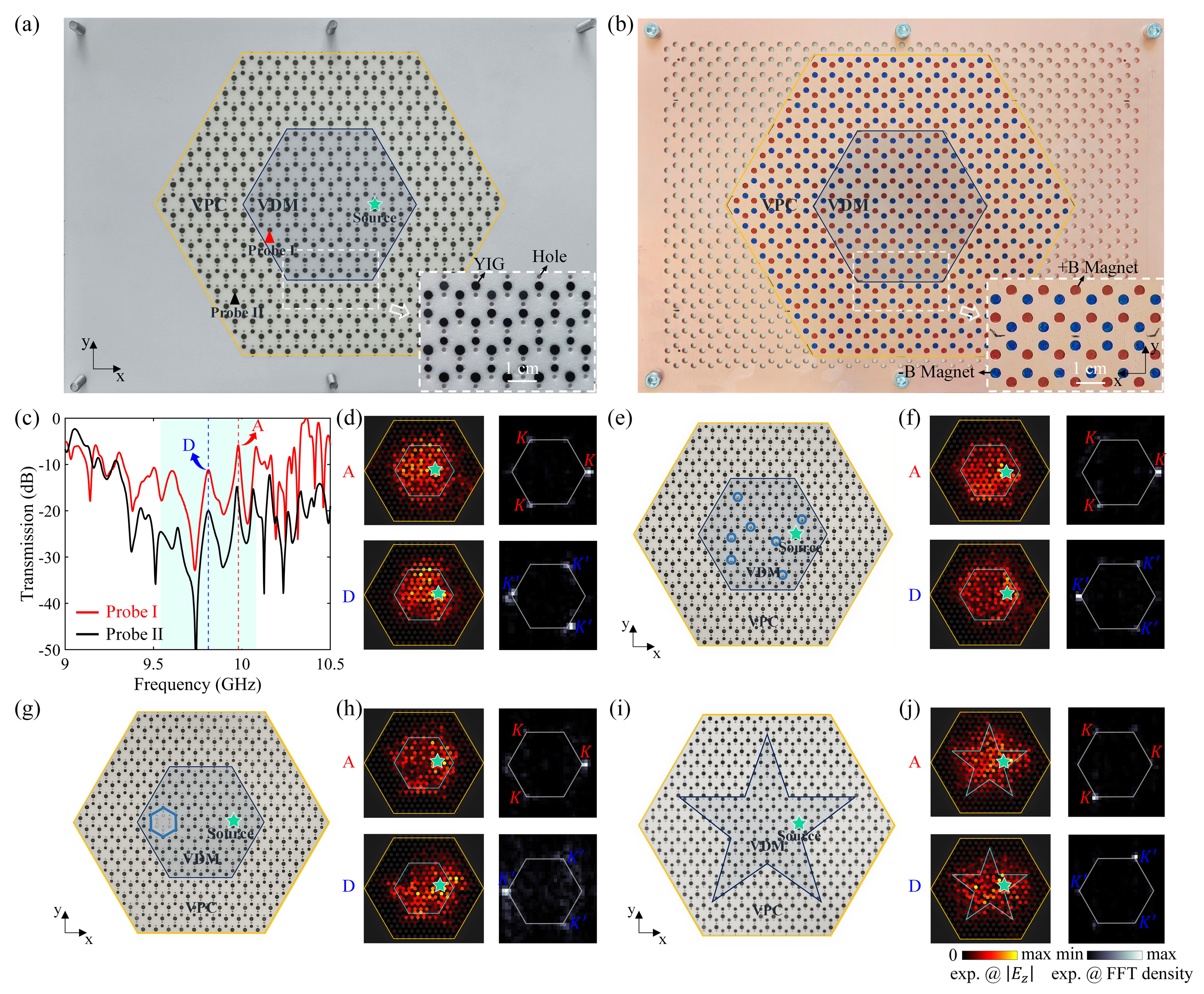}
\caption{\textbf{Experimental demonstration of PCVBC.} (a) Top
view of the sample with a honeycomb lattice of YIG rods (black dots)
fixed in air foam. The cyan star represents a point source, and the red
and black triangles indicate two probes I and II in the VDM core and VPC
cladding, respectively. (b) Bottom view of the sample with a honeycomb
lattice of permanent magnets to magnetize the YIG rods, with red and
blue representing the \(+B\) and \(-B\) magnetic fields. (c) Measured
transmission spectra for the two probes. The cyan shaded region denotes
the band gap, and the two resonance peaks A and D correspond to the K
and K' valley chiral bulk cavity modes. (d) Measured
\(\left| E_{z} \right|\) field distributions (left panel) and Fourier
intensities (right panel) of the two chiral valley bulk cavity modes A
and D. (e) Top view of the sample with a structural disorder where seven
random YIG rods (navy blue circles) are removed. (f) Measured
\(\left| E_{z} \right|\) field distributions (left panel) and Fourier
intensities (right panel) of the two chiral valley bulk cavity modes A
and D with a structural disorder. (g) Top view of the sample with an air
defect (navy blue hexagon) where six neighboring YIG rods are removed.
(h) Measured \(\left| E_{z} \right|\) field distributions (left panel)
and Fourier intensities (right panel) of the two chiral valley bulk
cavity modes A and D with an air defect. (i) Top view of the star-shaped
PCVBC. (j) Measured \(\left| E_{z} \right|\) field distributions (left
panel) and Fourier intensities (right panel) of the two chiral valley
bulk cavity modes A and D of the star-shaped PCVBC.}
\label{fig3}
\end{figure*}

Next, we experimentally demonstrate the PCVBC in a gyromagnetic photonic
crystal. The top and bottom views of the fabricated sample are presented
in Figs.~\ref{fig3}(a) and \ref{fig3}(b), respectively. The YIG rods (black dots) are
embedded in an air foam to fix their positions and are biased by
permanent magnets (red and blue dots) with opposing magnetic field
orientations. Note that the top metallic plate is removed to reveal the
internal structure of the sample (see Note 5 of the Supplementary
Material for details). A microwave antenna (cyan star) placed in the VDM
core serves as the point source, and two probe antennas (red and black
triangles) positioned in the VDM core and the VPC cladding measure the
corresponding transmission spectra (red and black lines), as shown in
Fig.~\ref{fig3}(c). Two distinct resonance peaks, labeled A (9.98 GHz) and D
(9.81 GHz), appear within the photonic band gap (cyan shaded region)
and correspond to the chiral K- and K'-valley bulk cavity modes shown in
Figs.~\ref{fig2}(f)--\ref{fig2}(h). The measured quality factor is approximately 204 (115)
for mode A (D). The left panels of Fig.~\ref{fig3}(d) show the measured electric
field distributions of these two chiral valley bulk cavity modes, which
remain tightly confined by the VPC cladding yet delocalized across the
entire VDM core. By Fourier transforming the measured electric field
distributions of these two cavity modes, we can obtain their measured
Fourier intensities, as shown in the right panels of Fig.~\ref{fig3}(d). The
results clearly demonstrate that mode A is K-valley-polarized, whereas
mode D is K'-valley-polarized, in agreement with the simulation results
shown in Figs.~\ref{fig2}(g) and \ref{fig2}(h).

To verify the robustness of the PCVBCs, we introduce various
perturbations into the cavity, including a structural disorder achieved
by randomly removing seven YIG rods (navy blue circles) in the VDM core
[Fig.~\ref{fig3}(e)], an air defect formed by removing six neighboring YIG
rods [Fig.~\ref{fig3}(g)], and shape variation realized by designing a
star-shaped cavity [Fig.~\ref{fig3}(i)]. The measured electric field profiles
[left panels of Figs.~\ref{fig3}(f), \ref{fig3}(h), and \ref{fig3}(j)] of the two PCVBC modes
with various perturbations remain tightly confined by the VPC cladding
yet delocalized across the entire VDM core, and their corresponding
Fourier spectra [right panels of Figs.~\ref{fig3}(f), \ref{fig3}(h), and \ref{fig3}(j)] further
confirm that their valley polarizations are well preserved. To quantify
robustness, we summarize the resonance frequencies, quality factors,
valley-polarization degrees, effective mode area, and transmission
spectra of the PCVBC modes under various perturbations in Note 6 of the
Supplementary Material. In all cases, the perturbations induce
resonance-frequency shifts of less than 0.09 GHz for both modes, while
the sign of the valley polarization degree remains unchanged. These
results demonstrate the robustness of PCVBCs against structural
imperfections and confirm their shape-invariant properties.

\section{Nonreciprocal Valley-Frequency Demultiplexer Based on PCVBC}

\begin{figure*}[t]
\centering
\includegraphics[width=0.90\linewidth]{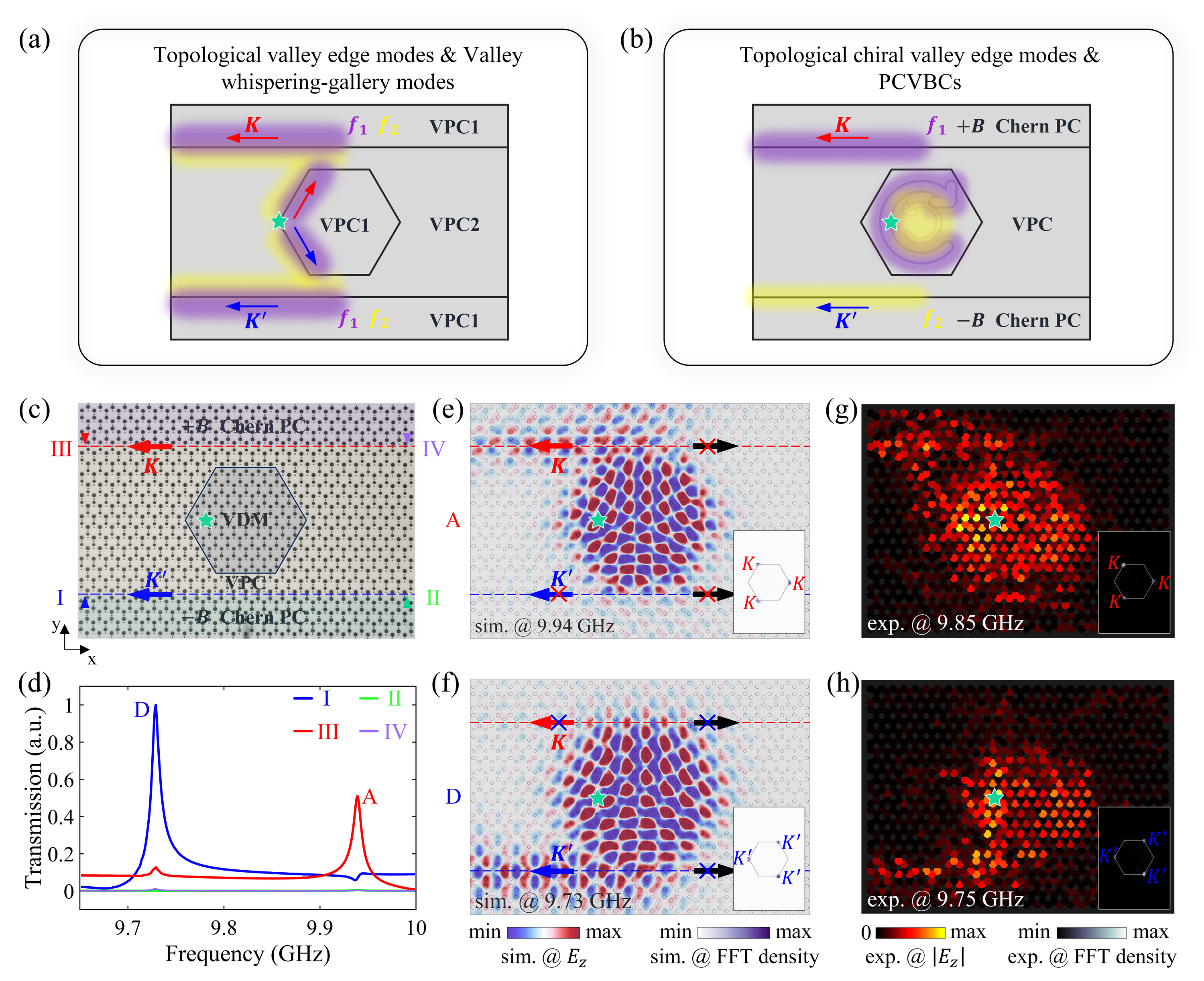}
\caption{\textbf{Nonreciprocal valley- and
frequency-demultiplexer based on PCVBC.} Schematic of topological
waveguide--cavity coupling systems based on (a) topological valley edge
modes and valley whispering-gallery modes, and (b) topological chiral
valley edge modes and PCVBC. (c) Photograph of a four-port nonreciprocal
valley- and frequency-demultiplexer comprising a PCVBC (yellow region)
and two Chern PCs (purple and green regions) with opposite magnetic
fluxes. The top and bottom interfaces (red and blue dashed lines)
between the VPC and the two Chern PCs host K-valley and K'-valley chiral
edge states, respectively. (d) Simulated transmission spectra of the
four output ports under the excitation of a point source (cyan star),
showing two transmission peaks, A and D, at ports III and I,
respectively. (e--f) Simulated \(\left| E_{z} \right|\) field
distributions and Fourier intensities (insets) demonstrating
nonreciprocal frequency- and valley-demultiplexing: (e) K-valley chiral
bulk cavity mode couples to the top interface at 9.94 GHz, and (f)
K'-valley chiral bulk cavity mode couples to the bottom interface at
9.73 GHz. (g--h) Measured \(\left| E_{z} \right|\) field distributions
and Fourier intensities (insets) at the two resonant transmission peaks
A (g) and D (h), respectively.}
\label{fig4}
\end{figure*}

Finally, we design a nonreciprocal valley--frequency demultiplexer based
on PCVBCs. In conventional topological waveguide--cavity coupling
systems\cite{ref13,ref25,ref47,ref48,ref49} based on reciprocal VPCs with TRS
[Fig.~\ref{fig4}(a)], a point source simultaneously excites both reciprocal
valley-polarized states (red and blue arrows) at the same frequency
(purple or yellow), allowing the whispering-gallery modes to couple to
the topological edge modes in both valley waveguides with different
valley polarization simultaneously (see Note 7 of the Supplementary
Material for details). In contrast, our nonreciprocal valley--frequency
demultiplexer [Fig.~\ref{fig4}(b)] enables frequency- and valley-selective
routing: at a given frequency, a point source excites only one chiral,
valley-polarized cavity mode (purple or yellow) that couples only to the
corresponding chiral-valley waveguide, thus realizing the
valley--frequency demultiplexing that cannot be achieved in conventional
schemes.

Fig.~\ref{fig4}(c) shows a photograph of the fabricated sample, which consists
of a PCVBC (yellow region) and two Chern PCs with opposite magnetic
fluxes (purple and green regions). The two interfaces (red and blue
dashed lines) between the VPC and the two Chern PCs give rise to chiral
valley edge states with opposite valley polarizations (red and blue
arrows). These interface states co-propagate leftward as K (K')-valley
chiral edge states at the top (bottom) interface. Consequently, the two
chiral valley bulk cavity modes, which possess different valley
polarizations and resonance frequencies, selectively couple to their
corresponding chiral valley-polarized waveguides. The simulated
transmission spectra in Fig.~\ref{fig4}(d) exhibit two distinct peaks at
9.94 GHz and 9.73 GHz, corresponding to the two chiral valley bulk
cavity modes A and D in Fig.~\ref{fig2}(f), respectively. The simulated electric
field distributions and Fourier intensities (insets) of the two
transmission peaks A and D are presented in Figs.~\ref{fig4}(e) and \ref{fig4}(f),
respectively, further confirming that the chiral K- and K'-valley bulk
cavity modes exclusively couple to the top and bottom chiral valley
waveguides and propagate leftward in a nonreciprocal manner (see Note 7
of the Supplementary Material for details). The experimental measurement
results [Figs.~\ref{fig4}(g) and \ref{fig4}(h)] agree well with the simulations,
thus verifying the nonreciprocal valley- and frequency-demultiplexing
functionality of the PCVBC using only a point source (cyan star) and
eliminating the need for chiral sources to selectively excite different
valley states.

\section{Discussion}

In summary, we have theoretically proposed and experimentally
demonstrated a PCVBC that supports robust, valley-polarized chiral bulk
cavity modes in gyromagnetic photonic crystals, where a gapless VDM core
is embedded within a VPC cladding. The cladding acts as a
symmetry-breaking potential that lifts the twofold intravalley
degeneracy of the Dirac bulk modes, giving rise to discrete, large-area
chiral valley bulk cavity modes at distinct frequencies. Experimentally,
we show that these chiral valley bulk cavity modes exhibit strong
robustness against structural perturbations and shape variations, and
leveraging their unique frequency--valley--chirality locking properties,
we realize a nonreciprocal valley- and frequency-demultiplexer that
enables frequency- and valley-selective demultiplexing---a capability
previously unattainable in conventional systems. Importantly, our
demultiplexer is driven by a point source and resolved by chirality,
eliminating the technologically demanding requirement for circularly
polarized excitation that has hindered the scalability of valleytronic
interconnects. Looking forward, we envision that this concept can be
extended to other physical systems such as acoustics, mechanics, and
electronics---for example, valley-selective bulk cavities in acoustics
could enable robust noise control, in elastic mechanics defect-immune
vibration isolation, and in valleytronic electronics low-power logic
using two-dimensional materials. Further envisioning includes cascaded
on-chip chiral networks, chiral bulk-cavity lasers with active gain
media, quantum interfaces for spin--photon entanglement, and
reconfigurable topological devices in which the cladding potential is
dynamically tuned to switch between valley states or to create
reprogrammable valley-routing networks. This work thus establishes a new
design paradigm for manipulating valley and chirality degrees of freedom
in bulk cavity modes and paves the way for large-area topological
photonic devices, including chiral lasers, filters, and scalable quantum
circuits.

\section*{Acknowledgments}

We acknowledge funding from the National Key R\&D Program of China
(Grants No. 2025YFA1412300 and 2023YFA1407700), the National Natural
Science Foundation of China (Grants No. 62361166627, 62375118, 62475225,
12404187 and 12304484), Guangdong Basic and Applied Basic Research
Foundation (Grants No. 2024A1515012770, 2024A1515012031 and
2024A1515011371), Shenzhen Science and Technology Innovation Commission
(Grants No. 20230802205352003 and JCYJ20240813113619025), and High-level
Special Funds (Grant No. G03034K004).

\section*{Author contributions}

Z.G. conceived the idea and initiated the project. H.C.L. performed the
theoretical calculation. Z.G., H.C.L., Z.Y.W., and Z.T.W designed the
experiments. H.C.L. fabricated the samples. H.C.L., Z.Y.W., and Z.T.W
carried out the measurements. J.L., H.R.X., X.X., Y.M., B.Y., J.M.C.,
B.Y.X., and Z.G. analyzed the results. H.C.L., Z.G., B.Y.X., and J.L.
wrote the manuscript. Z.G. and B.Y.X. revised the manuscript and
supervised the project.

\section*{Competing interests}

The authors declare no competing interests.

\section*{Correspondence and requests for materials}

\section*{Data availability}

All data that support the plots within this paper and other findings of
this study are available from the corresponding authors upon reasonable
request.

\bibliography{references}

\begin{thebibliography}{49}%
\makeatletter
\providecommand \@ifxundefined [1]{%
 \@ifx{#1\undefined}
}%
\providecommand \@ifnum [1]{%
 \ifnum #1\expandafter \@firstoftwo
 \else \expandafter \@secondoftwo
 \fi
}%
\providecommand \@ifx [1]{%
 \ifx #1\expandafter \@firstoftwo
 \else \expandafter \@secondoftwo
 \fi
}%
\providecommand \natexlab [1]{#1}%
\providecommand \enquote  [1]{``#1''}%
\providecommand \bibnamefont  [1]{#1}%
\providecommand \bibfnamefont [1]{#1}%
\providecommand \citenamefont [1]{#1}%
\providecommand \href@noop [0]{\@secondoftwo}%
\providecommand \href [0]{\begingroup \@sanitize@url \@href}%
\providecommand \@href[1]{\@@startlink{#1}\@@href}%
\providecommand \@@href[1]{\endgroup#1\@@endlink}%
\providecommand \@sanitize@url [0]{\catcode `\\12\catcode `\$12\catcode
  `\&12\catcode `\#12\catcode `\^12\catcode `\_12\catcode `\%12\relax}%
\providecommand \@@startlink[1]{}%
\providecommand \@@endlink[0]{}%
\providecommand \url  [0]{\begingroup\@sanitize@url \@url }%
\providecommand \@url [1]{\endgroup\@href {#1}{\urlprefix }}%
\providecommand \urlprefix  [0]{URL }%
\providecommand \Eprint [0]{\href }%
\providecommand \doibase [0]{http://dx.doi.org/}%
\providecommand \selectlanguage [0]{\@gobble}%
\providecommand \bibinfo  [0]{\@secondoftwo}%
\providecommand \bibfield  [0]{\@secondoftwo}%
\providecommand \translation [1]{[#1]}%
\providecommand \BibitemOpen [0]{}%
\providecommand \bibitemStop [0]{}%
\providecommand \bibitemNoStop [0]{.\EOS\space}%
\providecommand \EOS [0]{\spacefactor3000\relax}%
\providecommand \BibitemShut  [1]{\csname bibitem#1\endcsname}%
\let\auto@bib@innerbib\@empty
\bibitem [{\citenamefont {Lu}\ \emph {et~al.}(2014)\citenamefont {Lu},
  \citenamefont {Joannopoulos},\ and\ \citenamefont {Soljačić}}]{ref1}%
  \BibitemOpen
  \bibfield  {author} {\bibinfo {author} {\bibfnamefont {L.}~\bibnamefont
  {Lu}}, \bibinfo {author} {\bibfnamefont {J.~D.}\ \bibnamefont
  {Joannopoulos}}, \ and\ \bibinfo {author} {\bibfnamefont {M.}~\bibnamefont
  {Soljačić}},\ }\bibfield  {title} {\enquote {\bibinfo {title} {{Topological
  photonics}},}\ }\href@noop {} {\bibfield  {journal} {\bibinfo  {journal}
  {Nat. Photon.}\ }\textbf {\bibinfo {volume} {8}},\ \bibinfo {pages} {821}
  (\bibinfo {year} {2014})}\BibitemShut {NoStop}%
\bibitem [{\citenamefont {Liu}\ \emph {et~al.}(2022)\citenamefont {Liu} \emph
  {et~al.}}]{ref2}%
  \BibitemOpen
  \bibfield  {author} {\bibinfo {author} {\bibfnamefont {G.-G.}\ \bibnamefont
  {Liu}} \emph {et~al.},\ }\bibfield  {title} {\enquote {\bibinfo {title}
  {{Topological Chern vectors in three-dimensional photonic crystals}},}\
  }\href@noop {} {\bibfield  {journal} {\bibinfo  {journal} {Nature}\ }\textbf
  {\bibinfo {volume} {609}},\ \bibinfo {pages} {925} (\bibinfo {year}
  {2022})}\BibitemShut {NoStop}%
\bibitem [{\citenamefont {Wang}\ \emph {et~al.}(2008)\citenamefont {Wang},
  \citenamefont {Chong}, \citenamefont {Joannopoulos},\ and\ \citenamefont
  {Soljačić}}]{ref3}%
  \BibitemOpen
  \bibfield  {author} {\bibinfo {author} {\bibfnamefont {Z.}~\bibnamefont
  {Wang}}, \bibinfo {author} {\bibfnamefont {Y.~D.}\ \bibnamefont {Chong}},
  \bibinfo {author} {\bibfnamefont {J.~D.}\ \bibnamefont {Joannopoulos}}, \
  and\ \bibinfo {author} {\bibfnamefont {M.}~\bibnamefont {Soljačić}},\
  }\bibfield  {title} {\enquote {\bibinfo {title} {{Reflection-free one-way
  edge modes in a gyromagnetic photonic crystal}},}\ }\href@noop {} {\bibfield
  {journal} {\bibinfo  {journal} {Phys. Rev. Lett.}\ }\textbf {\bibinfo
  {volume} {100}},\ \bibinfo {pages} {013905} (\bibinfo {year}
  {2008})}\BibitemShut {NoStop}%
\bibitem [{\citenamefont {Haldane}\ and\ \citenamefont {Raghu}(2008)}]{ref4}%
  \BibitemOpen
  \bibfield  {author} {\bibinfo {author} {\bibfnamefont {F.~D.~M.}\
  \bibnamefont {Haldane}}\ and\ \bibinfo {author} {\bibfnamefont
  {S.}~\bibnamefont {Raghu}},\ }\bibfield  {title} {\enquote {\bibinfo {title}
  {{Possible realization of directional optical waveguides in photonic crystals
  with broken time-reversal symmetry}},}\ }\href@noop {} {\bibfield  {journal}
  {\bibinfo  {journal} {Phys. Rev. Lett.}\ }\textbf {\bibinfo {volume} {100}},\
  \bibinfo {pages} {013904} (\bibinfo {year} {2008})}\BibitemShut {NoStop}%
\bibitem [{\citenamefont {Khanikaev}(2013)}]{ref5}%
  \BibitemOpen
  \bibfield  {author} {\bibinfo {author} {\bibfnamefont {A.~B.}\ \bibnamefont
  {Khanikaev}},\ }\bibfield  {title} {\enquote {\bibinfo {title} {{S. Hossein
  Mousavi, W.-K. Tse, M. Kargarian, A. H. MacDonald, and G. Shvets, Photonic
  topological insulators}},}\ }\href@noop {} {\bibfield  {journal} {\bibinfo
  {journal} {Nat. Mater.}\ }\textbf {\bibinfo {volume} {12}},\ \bibinfo {pages}
  {233} (\bibinfo {year} {2013})}\BibitemShut {NoStop}%
\bibitem [{\citenamefont {Wang}\ \emph {et~al.}(2009)\citenamefont {Wang},
  \citenamefont {Chong}, \citenamefont {Joannopoulos},\ and\ \citenamefont
  {Soljačić}}]{ref6}%
  \BibitemOpen
  \bibfield  {author} {\bibinfo {author} {\bibfnamefont {Z.}~\bibnamefont
  {Wang}}, \bibinfo {author} {\bibfnamefont {Y.}~\bibnamefont {Chong}},
  \bibinfo {author} {\bibfnamefont {J.~D.}\ \bibnamefont {Joannopoulos}}, \
  and\ \bibinfo {author} {\bibfnamefont {M.}~\bibnamefont {Soljačić}},\
  }\bibfield  {title} {\enquote {\bibinfo {title} {{Observation of
  unidirectional backscattering-immune topological electromagnetic states}},}\
  }\href@noop {} {\bibfield  {journal} {\bibinfo  {journal} {Nature}\ }\textbf
  {\bibinfo {volume} {461}},\ \bibinfo {pages} {772} (\bibinfo {year}
  {2009})}\BibitemShut {NoStop}%
\bibitem [{\citenamefont {Raghu}\ and\ \citenamefont {Haldane}(2008)}]{ref7}%
  \BibitemOpen
  \bibfield  {author} {\bibinfo {author} {\bibfnamefont {S.}~\bibnamefont
  {Raghu}}\ and\ \bibinfo {author} {\bibfnamefont {F.~D.~M.}\ \bibnamefont
  {Haldane}},\ }\bibfield  {title} {\enquote {\bibinfo {title} {{Analogs of
  quantum-Hall-effect edge states in photonic crystals}},}\ }\href@noop {}
  {\bibfield  {journal} {\bibinfo  {journal} {Phys. Rev. A}\ }\textbf {\bibinfo
  {volume} {78}},\ \bibinfo {pages} {033834} (\bibinfo {year}
  {2008})}\BibitemShut {NoStop}%
\bibitem [{\citenamefont {Jia}\ \emph {et~al.}(2023)\citenamefont {Jia} \emph
  {et~al.}}]{ref8}%
  \BibitemOpen
  \bibfield  {author} {\bibinfo {author} {\bibfnamefont {R.}~\bibnamefont
  {Jia}} \emph {et~al.},\ }\bibfield  {title} {\enquote {\bibinfo {title}
  {{Valley-conserved topological integrated antenna for 100-Gbps THz 6G
  wireless}},}\ }\href@noop {} {\bibfield  {journal} {\bibinfo  {journal} {Sci.
  Adv.}\ }\textbf {\bibinfo {volume} {9}},\ \bibinfo {pages} {eadi8500}
  (\bibinfo {year} {2023})}\BibitemShut {NoStop}%
\bibitem [{\citenamefont {Duan}\ \emph {et~al.}(2023)\citenamefont {Duan},
  \citenamefont {Wang}, \citenamefont {Rong}, \citenamefont {Liu},
  \citenamefont {Gorovoy}, \citenamefont {Mukherjee}, \citenamefont {Kleiner},
  \citenamefont {Koren},\ and\ \citenamefont {Hasman}}]{ref9}%
  \BibitemOpen
  \bibfield  {author} {\bibinfo {author} {\bibfnamefont {X.}~\bibnamefont
  {Duan}}, \bibinfo {author} {\bibfnamefont {B.}~\bibnamefont {Wang}}, \bibinfo
  {author} {\bibfnamefont {K.}~\bibnamefont {Rong}}, \bibinfo {author}
  {\bibfnamefont {C.-l.}\ \bibnamefont {Liu}}, \bibinfo {author} {\bibfnamefont
  {V.}~\bibnamefont {Gorovoy}}, \bibinfo {author} {\bibfnamefont
  {S.}~\bibnamefont {Mukherjee}}, \bibinfo {author} {\bibfnamefont
  {V.}~\bibnamefont {Kleiner}}, \bibinfo {author} {\bibfnamefont
  {E.}~\bibnamefont {Koren}}, \ and\ \bibinfo {author} {\bibfnamefont
  {E.}~\bibnamefont {Hasman}},\ }\bibfield  {title} {\enquote {\bibinfo {title}
  {{Valley-addressable monolayer lasing through spin-controlled Berry phase
  photonic cavities}},}\ }\href@noop {} {\bibfield  {journal} {\bibinfo
  {journal} {Science}\ }\textbf {\bibinfo {volume} {381}},\ \bibinfo {pages}
  {1429} (\bibinfo {year} {2023})}\BibitemShut {NoStop}%
\bibitem [{\citenamefont {Dong}\ \emph {et~al.}(2017)\citenamefont {Dong},
  \citenamefont {Chen}, \citenamefont {Zhu}, \citenamefont {Wang},\ and\
  \citenamefont {Zhang}}]{ref10}%
  \BibitemOpen
  \bibfield  {author} {\bibinfo {author} {\bibfnamefont {J.-W.}\ \bibnamefont
  {Dong}}, \bibinfo {author} {\bibfnamefont {X.-D.}\ \bibnamefont {Chen}},
  \bibinfo {author} {\bibfnamefont {H.}~\bibnamefont {Zhu}}, \bibinfo {author}
  {\bibfnamefont {Y.}~\bibnamefont {Wang}}, \ and\ \bibinfo {author}
  {\bibfnamefont {X.}~\bibnamefont {Zhang}},\ }\bibfield  {title} {\enquote
  {\bibinfo {title} {{Valley photonic crystals for control of spin and
  topology}},}\ }\href@noop {} {\bibfield  {journal} {\bibinfo  {journal} {Nat.
  Mater.}\ }\textbf {\bibinfo {volume} {16}},\ \bibinfo {pages} {298} (\bibinfo
  {year} {2017})}\BibitemShut {NoStop}%
\bibitem [{\citenamefont {Rycerz}\ \emph {et~al.}(2007)\citenamefont {Rycerz},
  \citenamefont {Tworzydło},\ and\ \citenamefont {Beenakker}}]{ref11}%
  \BibitemOpen
  \bibfield  {author} {\bibinfo {author} {\bibfnamefont {A.}~\bibnamefont
  {Rycerz}}, \bibinfo {author} {\bibfnamefont {J.}~\bibnamefont {Tworzydło}},
  \ and\ \bibinfo {author} {\bibfnamefont {C.~W.~J.}\ \bibnamefont
  {Beenakker}},\ }\bibfield  {title} {\enquote {\bibinfo {title} {{Valley
  filter and valley valve in graphene}},}\ }\href@noop {} {\bibfield  {journal}
  {\bibinfo  {journal} {Nat. Phys.}\ }\textbf {\bibinfo {volume} {3}},\
  \bibinfo {pages} {172} (\bibinfo {year} {2007})}\BibitemShut {NoStop}%
\bibitem [{\citenamefont {Wang}\ \emph {et~al.}(2022)\citenamefont {Wang} \emph
  {et~al.}}]{ref12}%
  \BibitemOpen
  \bibfield  {author} {\bibinfo {author} {\bibfnamefont {H.}~\bibnamefont
  {Wang}} \emph {et~al.},\ }\bibfield  {title} {\enquote {\bibinfo {title}
  {{Ultracompact topological photonic switch based on valley-vortex-enhanced
  high-efficiency phase shift}},}\ }\href@noop {} {\bibfield  {journal}
  {\bibinfo  {journal} {Light Sci. Appl.}\ }\textbf {\bibinfo {volume} {11}},\
  \bibinfo {pages} {292} (\bibinfo {year} {2022})}\BibitemShut {NoStop}%
\bibitem [{\citenamefont {Chua}\ \emph {et~al.}(2025)\citenamefont {Chua} \emph
  {et~al.}}]{ref13}%
  \BibitemOpen
  \bibfield  {author} {\bibinfo {author} {\bibfnamefont {Y.}~\bibnamefont
  {Chua}} \emph {et~al.},\ }\bibfield  {title} {\enquote {\bibinfo {title}
  {{Topological quantum cascade laser with Dirac-scaled valley edge modes}},}\
  }\href@noop {} {\bibfield  {journal} {\bibinfo  {journal} {Nat. Commun.}\
  }\textbf {\bibinfo {volume} {16}},\ \bibinfo {pages} {11484} (\bibinfo {year}
  {2025})}\BibitemShut {NoStop}%
\bibitem [{\citenamefont {Shi}\ \emph {et~al.}(2026)\citenamefont {Shi},
  \citenamefont {Wang},\ and\ \citenamefont {Lan}}]{ref14}%
  \BibitemOpen
  \bibfield  {author} {\bibinfo {author} {\bibfnamefont {H.}~\bibnamefont
  {Shi}}, \bibinfo {author} {\bibfnamefont {H.}~\bibnamefont {Wang}}, \ and\
  \bibinfo {author} {\bibfnamefont {Z.}~\bibnamefont {Lan}},\ }\bibfield
  {title} {\enquote {\bibinfo {title} {{Topological antennas empower
  communications}},}\ }\href@noop {} {\bibfield  {journal} {\bibinfo  {journal}
  {Nat. Photon.}\ }\textbf {\bibinfo {volume} {20}},\ \bibinfo {pages} {245}
  (\bibinfo {year} {2026})}\BibitemShut {NoStop}%
\bibitem [{\citenamefont {Yang}\ \emph {et~al.}(2020)\citenamefont {Yang},
  \citenamefont {Yamagami}, \citenamefont {Yu}, \citenamefont {Pitchappa},
  \citenamefont {Webber}, \citenamefont {Zhang}, \citenamefont {Fujita},
  \citenamefont {Nagatsuma},\ and\ \citenamefont {Singh}}]{ref15}%
  \BibitemOpen
  \bibfield  {author} {\bibinfo {author} {\bibfnamefont {Y.}~\bibnamefont
  {Yang}}, \bibinfo {author} {\bibfnamefont {Y.}~\bibnamefont {Yamagami}},
  \bibinfo {author} {\bibfnamefont {X.}~\bibnamefont {Yu}}, \bibinfo {author}
  {\bibfnamefont {P.}~\bibnamefont {Pitchappa}}, \bibinfo {author}
  {\bibfnamefont {J.}~\bibnamefont {Webber}}, \bibinfo {author} {\bibfnamefont
  {B.}~\bibnamefont {Zhang}}, \bibinfo {author} {\bibfnamefont
  {M.}~\bibnamefont {Fujita}}, \bibinfo {author} {\bibfnamefont
  {T.}~\bibnamefont {Nagatsuma}}, \ and\ \bibinfo {author} {\bibfnamefont
  {R.}~\bibnamefont {Singh}},\ }\bibfield  {title} {\enquote {\bibinfo {title}
  {{Terahertz topological photonics for on-chip communication}},}\ }\href@noop
  {} {\bibfield  {journal} {\bibinfo  {journal} {Nat. Photon.}\ }\textbf
  {\bibinfo {volume} {14}},\ \bibinfo {pages} {446} (\bibinfo {year}
  {2020})}\BibitemShut {NoStop}%
\bibitem [{\citenamefont {He}\ \emph {et~al.}(2019)\citenamefont {He},
  \citenamefont {Liang}, \citenamefont {Yuan}, \citenamefont {Qiu},
  \citenamefont {Chen}, \citenamefont {Zhao},\ and\ \citenamefont
  {Dong}}]{ref16}%
  \BibitemOpen
  \bibfield  {author} {\bibinfo {author} {\bibfnamefont {X.-T.}\ \bibnamefont
  {He}}, \bibinfo {author} {\bibfnamefont {E.-T.}\ \bibnamefont {Liang}},
  \bibinfo {author} {\bibfnamefont {J.-J.}\ \bibnamefont {Yuan}}, \bibinfo
  {author} {\bibfnamefont {H.-Y.}\ \bibnamefont {Qiu}}, \bibinfo {author}
  {\bibfnamefont {X.-D.}\ \bibnamefont {Chen}}, \bibinfo {author}
  {\bibfnamefont {F.-L.}\ \bibnamefont {Zhao}}, \ and\ \bibinfo {author}
  {\bibfnamefont {J.-W.}\ \bibnamefont {Dong}},\ }\bibfield  {title} {\enquote
  {\bibinfo {title} {{A silicon-on-insulator slab for topological valley
  transport}},}\ }\href@noop {} {\bibfield  {journal} {\bibinfo  {journal}
  {Nat. Commun.}\ }\textbf {\bibinfo {volume} {10}},\ \bibinfo {pages} {872}
  (\bibinfo {year} {2019})}\BibitemShut {NoStop}%
\bibitem [{\citenamefont {Shalaev}\ \emph {et~al.}(2019)\citenamefont
  {Shalaev}, \citenamefont {Walasik}, \citenamefont {Tsukernik}, \citenamefont
  {Xu},\ and\ \citenamefont {Litchinitser}}]{ref17}%
  \BibitemOpen
  \bibfield  {author} {\bibinfo {author} {\bibfnamefont {M.~I.}\ \bibnamefont
  {Shalaev}}, \bibinfo {author} {\bibfnamefont {W.}~\bibnamefont {Walasik}},
  \bibinfo {author} {\bibfnamefont {A.}~\bibnamefont {Tsukernik}}, \bibinfo
  {author} {\bibfnamefont {Y.}~\bibnamefont {Xu}}, \ and\ \bibinfo {author}
  {\bibfnamefont {N.~M.}\ \bibnamefont {Litchinitser}},\ }\bibfield  {title}
  {\enquote {\bibinfo {title} {{Robust topologically protected transport in
  photonic crystals at telecommunication wavelengths}},}\ }\href@noop {}
  {\bibfield  {journal} {\bibinfo  {journal} {Nat. Nanotechnol.}\ }\textbf
  {\bibinfo {volume} {14}},\ \bibinfo {pages} {31} (\bibinfo {year}
  {2019})}\BibitemShut {NoStop}%
\bibitem [{\citenamefont {Kang}\ \emph {et~al.}(2018)\citenamefont {Kang},
  \citenamefont {Ni}, \citenamefont {Cheng}, \citenamefont {Khanikaev},\ and\
  \citenamefont {Genack}}]{ref18}%
  \BibitemOpen
  \bibfield  {author} {\bibinfo {author} {\bibfnamefont {Y.}~\bibnamefont
  {Kang}}, \bibinfo {author} {\bibfnamefont {X.}~\bibnamefont {Ni}}, \bibinfo
  {author} {\bibfnamefont {X.}~\bibnamefont {Cheng}}, \bibinfo {author}
  {\bibfnamefont {A.~B.}\ \bibnamefont {Khanikaev}}, \ and\ \bibinfo {author}
  {\bibfnamefont {A.~Z.}\ \bibnamefont {Genack}},\ }\bibfield  {title}
  {\enquote {\bibinfo {title} {{Pseudo-spin–valley coupled edge states in a
  photonic topological insulator}},}\ }\href@noop {} {\bibfield  {journal}
  {\bibinfo  {journal} {Nat. Commun.}\ }\textbf {\bibinfo {volume} {9}},\
  \bibinfo {pages} {3029} (\bibinfo {year} {2018})}\BibitemShut {NoStop}%
\bibitem [{\citenamefont {Uemura}\ \emph {et~al.}(2024)\citenamefont {Uemura},
  \citenamefont {Moritake}, \citenamefont {Yoda}, \citenamefont {Chiba},
  \citenamefont {Tanaka}, \citenamefont {Ono}, \citenamefont {Kuramochi},\ and\
  \citenamefont {Notomi}}]{ref19}%
  \BibitemOpen
  \bibfield  {author} {\bibinfo {author} {\bibfnamefont {T.}~\bibnamefont
  {Uemura}}, \bibinfo {author} {\bibfnamefont {Y.}~\bibnamefont {Moritake}},
  \bibinfo {author} {\bibfnamefont {T.}~\bibnamefont {Yoda}}, \bibinfo {author}
  {\bibfnamefont {H.}~\bibnamefont {Chiba}}, \bibinfo {author} {\bibfnamefont
  {Y.}~\bibnamefont {Tanaka}}, \bibinfo {author} {\bibfnamefont
  {M.}~\bibnamefont {Ono}}, \bibinfo {author} {\bibfnamefont {E.}~\bibnamefont
  {Kuramochi}}, \ and\ \bibinfo {author} {\bibfnamefont {M.}~\bibnamefont
  {Notomi}},\ }\bibfield  {title} {\enquote {\bibinfo {title} {{Photonic
  topological phase transition induced by material phase transition}},}\
  }\href@noop {} {\bibfield  {journal} {\bibinfo  {journal} {Sci. Adv.}\
  }\textbf {\bibinfo {volume} {10}},\ \bibinfo {pages} {eadp7779} (\bibinfo
  {year} {2024})}\BibitemShut {NoStop}%
\bibitem [{\citenamefont {Wang}\ \emph {et~al.}(2026)\citenamefont {Wang},
  \citenamefont {Tan}, \citenamefont {Szriftgiser}, \citenamefont {Ducournau},\
  and\ \citenamefont {Singh}}]{ref20}%
  \BibitemOpen
  \bibfield  {author} {\bibinfo {author} {\bibfnamefont {W.}~\bibnamefont
  {Wang}}, \bibinfo {author} {\bibfnamefont {Y.~J.}\ \bibnamefont {Tan}},
  \bibinfo {author} {\bibfnamefont {P.}~\bibnamefont {Szriftgiser}}, \bibinfo
  {author} {\bibfnamefont {G.}~\bibnamefont {Ducournau}}, \ and\ \bibinfo
  {author} {\bibfnamefont {R.}~\bibnamefont {Singh}},\ }\bibfield  {title}
  {\enquote {\bibinfo {title} {{On-chip topological leaky-wave antenna for
  full-space terahertz wireless connectivity}},}\ }\href@noop {} {\bibfield
  {journal} {\bibinfo  {journal} {Nat. Photon.}\ }\textbf {\bibinfo {volume}
  {20}},\ \bibinfo {pages} {317} (\bibinfo {year} {2026})}\BibitemShut
  {NoStop}%
\bibitem [{\citenamefont {Wang}\ \emph {et~al.}(2024)\citenamefont {Wang},
  \citenamefont {Tan}, \citenamefont {Tan}, \citenamefont {Kumar},
  \citenamefont {Pitchappa}, \citenamefont {Szriftgiser}, \citenamefont
  {Ducournau},\ and\ \citenamefont {Singh}}]{ref21}%
  \BibitemOpen
  \bibfield  {author} {\bibinfo {author} {\bibfnamefont {W.}~\bibnamefont
  {Wang}}, \bibinfo {author} {\bibfnamefont {Y.~J.}\ \bibnamefont {Tan}},
  \bibinfo {author} {\bibfnamefont {T.~C.}\ \bibnamefont {Tan}}, \bibinfo
  {author} {\bibfnamefont {A.}~\bibnamefont {Kumar}}, \bibinfo {author}
  {\bibfnamefont {P.}~\bibnamefont {Pitchappa}}, \bibinfo {author}
  {\bibfnamefont {P.}~\bibnamefont {Szriftgiser}}, \bibinfo {author}
  {\bibfnamefont {G.}~\bibnamefont {Ducournau}}, \ and\ \bibinfo {author}
  {\bibfnamefont {R.}~\bibnamefont {Singh}},\ }\bibfield  {title} {\enquote
  {\bibinfo {title} {{On-chip topological beamformer for multi-link terahertz
  6G to XG wireless}},}\ }\href@noop {} {\bibfield  {journal} {\bibinfo
  {journal} {Nature}\ }\textbf {\bibinfo {volume} {632}},\ \bibinfo {pages}
  {522} (\bibinfo {year} {2024})}\BibitemShut {NoStop}%
\bibitem [{\citenamefont {Banerjee}\ \emph {et~al.}(2025)\citenamefont
  {Banerjee}, \citenamefont {Kumar}, \citenamefont {Tan}, \citenamefont
  {Gupta}, \citenamefont {Jia}, \citenamefont {Szriftgiser}, \citenamefont
  {Ducournau}, \citenamefont {Chong},\ and\ \citenamefont {Singh}}]{ref22}%
  \BibitemOpen
  \bibfield  {author} {\bibinfo {author} {\bibfnamefont {R.}~\bibnamefont
  {Banerjee}}, \bibinfo {author} {\bibfnamefont {A.}~\bibnamefont {Kumar}},
  \bibinfo {author} {\bibfnamefont {T.~C.}\ \bibnamefont {Tan}}, \bibinfo
  {author} {\bibfnamefont {M.}~\bibnamefont {Gupta}}, \bibinfo {author}
  {\bibfnamefont {R.}~\bibnamefont {Jia}}, \bibinfo {author} {\bibfnamefont
  {P.}~\bibnamefont {Szriftgiser}}, \bibinfo {author} {\bibfnamefont
  {G.}~\bibnamefont {Ducournau}}, \bibinfo {author} {\bibfnamefont
  {Y.}~\bibnamefont {Chong}}, \ and\ \bibinfo {author} {\bibfnamefont
  {R.}~\bibnamefont {Singh}},\ }\bibfield  {title} {\enquote {\bibinfo {title}
  {{On-chip amorphous terahertz topological photonic interconnects}},}\
  }\href@noop {} {\bibfield  {journal} {\bibinfo  {journal} {Sci. Adv.}\
  }\textbf {\bibinfo {volume} {11}},\ \bibinfo {pages} {eadu2526} (\bibinfo
  {year} {2025})}\BibitemShut {NoStop}%
\bibitem [{\citenamefont {Rosiek}\ \emph {et~al.}(2023)\citenamefont {Rosiek},
  \citenamefont {Arregui}, \citenamefont {Vladimirova},\ and\ \citenamefont
  {Albrechtsen}}]{ref23}%
  \BibitemOpen
  \bibfield  {author} {\bibinfo {author} {\bibfnamefont {C.~A.}\ \bibnamefont
  {Rosiek}}, \bibinfo {author} {\bibfnamefont {G.}~\bibnamefont {Arregui}},
  \bibinfo {author} {\bibfnamefont {A.}~\bibnamefont {Vladimirova}}, \ and\
  \bibinfo {author} {\bibfnamefont {M.}~\bibnamefont {Albrechtsen}},\
  }\bibfield  {title} {\enquote {\bibinfo {title} {{B. Vosoughi Lahijani, R. E.
  Christiansen, and S. Stobbe, Observation of strong backscattering in
  valley-Hall photonic topological interface modes}},}\ }\href@noop {}
  {\bibfield  {journal} {\bibinfo  {journal} {Nat. Photon.}\ }\textbf {\bibinfo
  {volume} {17}},\ \bibinfo {pages} {386} (\bibinfo {year} {2023})}\BibitemShut
  {NoStop}%
\bibitem [{\citenamefont {Liu}\ \emph {et~al.}(2020)\citenamefont {Liu} \emph
  {et~al.}}]{ref24}%
  \BibitemOpen
  \bibfield  {author} {\bibinfo {author} {\bibfnamefont {G.-G.}\ \bibnamefont
  {Liu}} \emph {et~al.},\ }\bibfield  {title} {\enquote {\bibinfo {title}
  {{Observation of an unpaired photonic Dirac point}},}\ }\href@noop {}
  {\bibfield  {journal} {\bibinfo  {journal} {Nat. Commun.}\ }\textbf {\bibinfo
  {volume} {11}},\ \bibinfo {pages} {1873} (\bibinfo {year}
  {2020})}\BibitemShut {NoStop}%
\bibitem [{\citenamefont {Zeng}\ \emph {et~al.}(2020)\citenamefont {Zeng} \emph
  {et~al.}}]{ref25}%
  \BibitemOpen
  \bibfield  {author} {\bibinfo {author} {\bibfnamefont {Y.}~\bibnamefont
  {Zeng}} \emph {et~al.},\ }\bibfield  {title} {\enquote {\bibinfo {title}
  {{Electrically pumped topological laser with valley edge modes}},}\
  }\href@noop {} {\bibfield  {journal} {\bibinfo  {journal} {Nature}\ }\textbf
  {\bibinfo {volume} {578}},\ \bibinfo {pages} {246} (\bibinfo {year}
  {2020})}\BibitemShut {NoStop}%
\bibitem [{\citenamefont {Arora}\ \emph {et~al.}(2021)\citenamefont {Arora},
  \citenamefont {Bauer}, \citenamefont {Barczyk}, \citenamefont {Verhagen},\
  and\ \citenamefont {Kuipers}}]{ref26}%
  \BibitemOpen
  \bibfield  {author} {\bibinfo {author} {\bibfnamefont {S.}~\bibnamefont
  {Arora}}, \bibinfo {author} {\bibfnamefont {T.}~\bibnamefont {Bauer}},
  \bibinfo {author} {\bibfnamefont {R.}~\bibnamefont {Barczyk}}, \bibinfo
  {author} {\bibfnamefont {E.}~\bibnamefont {Verhagen}}, \ and\ \bibinfo
  {author} {\bibfnamefont {L.}~\bibnamefont {Kuipers}},\ }\bibfield  {title}
  {\enquote {\bibinfo {title} {{Direct quantification of topological protection
  in symmetry-protected photonic edge states at telecom wavelengths}},}\
  }\href@noop {} {\bibfield  {journal} {\bibinfo  {journal} {Light Sci. Appl.}\
  }\textbf {\bibinfo {volume} {10}},\ \bibinfo {pages} {9} (\bibinfo {year}
  {2021})}\BibitemShut {NoStop}%
\bibitem [{\citenamefont {Wu}\ \emph {et~al.}(2017)\citenamefont {Wu},
  \citenamefont {Meng}, \citenamefont {Tian}, \citenamefont {Huang},
  \citenamefont {Xiang}, \citenamefont {Han},\ and\ \citenamefont
  {Wen}}]{ref27}%
  \BibitemOpen
  \bibfield  {author} {\bibinfo {author} {\bibfnamefont {X.}~\bibnamefont
  {Wu}}, \bibinfo {author} {\bibfnamefont {Y.}~\bibnamefont {Meng}}, \bibinfo
  {author} {\bibfnamefont {J.}~\bibnamefont {Tian}}, \bibinfo {author}
  {\bibfnamefont {Y.}~\bibnamefont {Huang}}, \bibinfo {author} {\bibfnamefont
  {H.}~\bibnamefont {Xiang}}, \bibinfo {author} {\bibfnamefont
  {D.}~\bibnamefont {Han}}, \ and\ \bibinfo {author} {\bibfnamefont
  {W.}~\bibnamefont {Wen}},\ }\bibfield  {title} {\enquote {\bibinfo {title}
  {{Direct observation of valley-polarized topological edge states in designer
  surface plasmon crystals}},}\ }\href@noop {} {\bibfield  {journal} {\bibinfo
  {journal} {Nat. Commun.}\ }\textbf {\bibinfo {volume} {8}},\ \bibinfo {pages}
  {1304} (\bibinfo {year} {2017})}\BibitemShut {NoStop}%
\bibitem [{\citenamefont {Liu}\ \emph {et~al.}(2025)\citenamefont {Liu} \emph
  {et~al.}}]{ref28}%
  \BibitemOpen
  \bibfield  {author} {\bibinfo {author} {\bibfnamefont {J.-W.}\ \bibnamefont
  {Liu}} \emph {et~al.},\ }\bibfield  {title} {\enquote {\bibinfo {title}
  {{Chiral valley edge states based on Dirac mass engineering}},}\ }\href@noop
  {} {\bibfield  {journal} {\bibinfo  {journal} {Nat. Commun.}\ }\textbf
  {\bibinfo {volume} {16}},\ \bibinfo {pages} {11256} (\bibinfo {year}
  {2025})}\BibitemShut {NoStop}%
\bibitem [{\citenamefont {Muis}\ \emph {et~al.}(2025)\citenamefont {Muis},
  \citenamefont {Li}, \citenamefont {Barczyk}, \citenamefont {Arora},
  \citenamefont {Kuipers}, \citenamefont {Shvets},\ and\ \citenamefont
  {Verhagen}}]{ref29}%
  \BibitemOpen
  \bibfield  {author} {\bibinfo {author} {\bibfnamefont {D.}~\bibnamefont
  {Muis}}, \bibinfo {author} {\bibfnamefont {Y.}~\bibnamefont {Li}}, \bibinfo
  {author} {\bibfnamefont {R.}~\bibnamefont {Barczyk}}, \bibinfo {author}
  {\bibfnamefont {S.}~\bibnamefont {Arora}}, \bibinfo {author} {\bibfnamefont
  {L.}~\bibnamefont {Kuipers}}, \bibinfo {author} {\bibfnamefont
  {G.}~\bibnamefont {Shvets}}, \ and\ \bibinfo {author} {\bibfnamefont
  {E.}~\bibnamefont {Verhagen}},\ }\bibfield  {title} {\enquote {\bibinfo
  {title} {{Broadband localization of light at the termination of a topological
  photonic waveguide}},}\ }\href@noop {} {\bibfield  {journal} {\bibinfo
  {journal} {Sci. Adv.}\ }\textbf {\bibinfo {volume} {11}},\ \bibinfo {pages}
  {eadr9569} (\bibinfo {year} {2025})}\BibitemShut {NoStop}%
\bibitem [{\citenamefont {Li}\ \emph {et~al.}(2020)\citenamefont {Li},
  \citenamefont {Yu}, \citenamefont {Liu}, \citenamefont {Zhang},\ and\
  \citenamefont {Shvets}}]{ref30}%
  \BibitemOpen
  \bibfield  {author} {\bibinfo {author} {\bibfnamefont {Y.}~\bibnamefont
  {Li}}, \bibinfo {author} {\bibfnamefont {Y.}~\bibnamefont {Yu}}, \bibinfo
  {author} {\bibfnamefont {F.}~\bibnamefont {Liu}}, \bibinfo {author}
  {\bibfnamefont {B.}~\bibnamefont {Zhang}}, \ and\ \bibinfo {author}
  {\bibfnamefont {G.}~\bibnamefont {Shvets}},\ }\bibfield  {title} {\enquote
  {\bibinfo {title} {{Topology-controlled photonic cavity based on the
  near-conservation of the valley degree of freedom}},}\ }\href@noop {}
  {\bibfield  {journal} {\bibinfo  {journal} {Phys. Rev. Lett.}\ }\textbf
  {\bibinfo {volume} {125}},\ \bibinfo {pages} {213902} (\bibinfo {year}
  {2020})}\BibitemShut {NoStop}%
\bibitem [{\citenamefont {Gong}\ \emph {et~al.}(2020)\citenamefont {Gong},
  \citenamefont {Wong}, \citenamefont {Bennett}, \citenamefont {Huffaker},\
  and\ \citenamefont {Oh}}]{ref31}%
  \BibitemOpen
  \bibfield  {author} {\bibinfo {author} {\bibfnamefont {Y.}~\bibnamefont
  {Gong}}, \bibinfo {author} {\bibfnamefont {S.}~\bibnamefont {Wong}}, \bibinfo
  {author} {\bibfnamefont {A.~J.}\ \bibnamefont {Bennett}}, \bibinfo {author}
  {\bibfnamefont {D.~L.}\ \bibnamefont {Huffaker}}, \ and\ \bibinfo {author}
  {\bibfnamefont {S.~S.}\ \bibnamefont {Oh}},\ }\bibfield  {title} {\enquote
  {\bibinfo {title} {{Topological insulator laser using valley-Hall photonic
  crystals}},}\ }\href@noop {} {\bibfield  {journal} {\bibinfo  {journal} {ACS
  Photonics}\ }\textbf {\bibinfo {volume} {7}},\ \bibinfo {pages} {2089}
  (\bibinfo {year} {2020})}\BibitemShut {NoStop}%
\bibitem [{\citenamefont {Yan}\ \emph {et~al.}(2025)\citenamefont {Yan} \emph
  {et~al.}}]{ref32}%
  \BibitemOpen
  \bibfield  {author} {\bibinfo {author} {\bibfnamefont {B.}~\bibnamefont
  {Yan}} \emph {et~al.},\ }\bibfield  {title} {\enquote {\bibinfo {title}
  {{Realization of topology-controlled photonic cavities in a valley photonic
  crystal}},}\ }\href@noop {} {\bibfield  {journal} {\bibinfo  {journal} {Phys.
  Rev. Lett.}\ }\textbf {\bibinfo {volume} {134}},\ \bibinfo {pages} {033803}
  (\bibinfo {year} {2025})}\BibitemShut {NoStop}%
\bibitem [{\citenamefont {Lu}\ \emph {et~al.}(2017)\citenamefont {Lu},
  \citenamefont {Qiu}, \citenamefont {Ye}, \citenamefont {Fan}, \citenamefont
  {Ke}, \citenamefont {Zhang},\ and\ \citenamefont {Liu}}]{ref33}%
  \BibitemOpen
  \bibfield  {author} {\bibinfo {author} {\bibfnamefont {J.}~\bibnamefont
  {Lu}}, \bibinfo {author} {\bibfnamefont {C.}~\bibnamefont {Qiu}}, \bibinfo
  {author} {\bibfnamefont {L.}~\bibnamefont {Ye}}, \bibinfo {author}
  {\bibfnamefont {X.}~\bibnamefont {Fan}}, \bibinfo {author} {\bibfnamefont
  {M.}~\bibnamefont {Ke}}, \bibinfo {author} {\bibfnamefont {F.}~\bibnamefont
  {Zhang}}, \ and\ \bibinfo {author} {\bibfnamefont {Z.}~\bibnamefont {Liu}},\
  }\bibfield  {title} {\enquote {\bibinfo {title} {{Observation of topological
  valley transport of sound in sonic crystals}},}\ }\href@noop {} {\bibfield
  {journal} {\bibinfo  {journal} {Nat. Phys.}\ }\textbf {\bibinfo {volume}
  {13}},\ \bibinfo {pages} {369} (\bibinfo {year} {2017})}\BibitemShut
  {NoStop}%
\bibitem [{\citenamefont {Jin}\ \emph {et~al.}(2024)\citenamefont {Jin} \emph
  {et~al.}}]{ref34}%
  \BibitemOpen
  \bibfield  {author} {\bibinfo {author} {\bibfnamefont {F.}~\bibnamefont
  {Jin}} \emph {et~al.},\ }\bibfield  {title} {\enquote {\bibinfo {title}
  {{Observation of perovskite topological valley exciton-polaritons at room
  temperature}},}\ }\href@noop {} {\bibfield  {journal} {\bibinfo  {journal}
  {Nat. Commun.}\ }\textbf {\bibinfo {volume} {15}},\ \bibinfo {pages} {10563}
  (\bibinfo {year} {2024})}\BibitemShut {NoStop}%
\bibitem [{\citenamefont {Leykam}\ \emph {et~al.}(2026)\citenamefont {Leykam},
  \citenamefont {Xue}, \citenamefont {Zhang},\ and\ \citenamefont
  {Chong}}]{ref35}%
  \BibitemOpen
  \bibfield  {author} {\bibinfo {author} {\bibfnamefont {D.}~\bibnamefont
  {Leykam}}, \bibinfo {author} {\bibfnamefont {H.}~\bibnamefont {Xue}},
  \bibinfo {author} {\bibfnamefont {B.}~\bibnamefont {Zhang}}, \ and\ \bibinfo
  {author} {\bibfnamefont {Y.~D.}\ \bibnamefont {Chong}},\ }\bibfield  {title}
  {\enquote {\bibinfo {title} {{Limitations and possibilities of topological
  photonics}},}\ }\href@noop {} {\bibfield  {journal} {\bibinfo  {journal}
  {Nat. Rev. Phys.}\ }\textbf {\bibinfo {volume} {8}},\ \bibinfo {pages} {55}
  (\bibinfo {year} {2026})}\BibitemShut {NoStop}%
\bibitem [{\citenamefont {Wu}\ \emph {et~al.}(2019)\citenamefont {Wu} \emph
  {et~al.}}]{ref36}%
  \BibitemOpen
  \bibfield  {author} {\bibinfo {author} {\bibfnamefont {X.}~\bibnamefont {Wu}}
  \emph {et~al.},\ }\bibfield  {title} {\enquote {\bibinfo {title} {{Interlayer
  topological transport and devices based on layer pseudospins in photonic
  valley-Hall phases}},}\ }\href@noop {} {\bibfield  {journal} {\bibinfo
  {journal} {Adv. Opt. Mater.}\ }\textbf {\bibinfo {volume} {7}},\ \bibinfo
  {pages} {1900872} (\bibinfo {year} {2019})}\BibitemShut {NoStop}%
\bibitem [{\citenamefont {Yu}\ \emph {et~al.}(2024)\citenamefont {Yu},
  \citenamefont {Arora},\ and\ \citenamefont {Kuipers}}]{ref37}%
  \BibitemOpen
  \bibfield  {author} {\bibinfo {author} {\bibfnamefont {D.}~\bibnamefont
  {Yu}}, \bibinfo {author} {\bibfnamefont {S.}~\bibnamefont {Arora}}, \ and\
  \bibinfo {author} {\bibfnamefont {L.}~\bibnamefont {Kuipers}},\ }\bibfield
  {title} {\enquote {\bibinfo {title} {{Impact of transforming interface
  geometry on edge states in valley photonic crystals}},}\ }\href@noop {}
  {\bibfield  {journal} {\bibinfo  {journal} {Phys. Rev. Lett.}\ }\textbf
  {\bibinfo {volume} {132}},\ \bibinfo {pages} {116901} (\bibinfo {year}
  {2024})}\BibitemShut {NoStop}%
\bibitem [{\citenamefont {Ma}\ and\ \citenamefont {Shvets}(2016)}]{ref38}%
  \BibitemOpen
  \bibfield  {author} {\bibinfo {author} {\bibfnamefont {T.}~\bibnamefont
  {Ma}}\ and\ \bibinfo {author} {\bibfnamefont {G.}~\bibnamefont {Shvets}},\
  }\bibfield  {title} {\enquote {\bibinfo {title} {{All-Si valley-Hall photonic
  topological insulator}},}\ }\href@noop {} {\bibfield  {journal} {\bibinfo
  {journal} {New J. Phys.}\ }\textbf {\bibinfo {volume} {18}},\ \bibinfo
  {pages} {025012} (\bibinfo {year} {2016})}\BibitemShut {NoStop}%
\bibitem [{\citenamefont {Chen}\ \emph {et~al.}(2025)\citenamefont {Chen},
  \citenamefont {Zheng}, \citenamefont {Yang}, \citenamefont {Shi},
  \citenamefont {Li},\ and\ \citenamefont {Qiu}}]{ref39}%
  \BibitemOpen
  \bibfield  {author} {\bibinfo {author} {\bibfnamefont {J.}~\bibnamefont
  {Chen}}, \bibinfo {author} {\bibfnamefont {Y.}~\bibnamefont {Zheng}},
  \bibinfo {author} {\bibfnamefont {S.}~\bibnamefont {Yang}}, \bibinfo {author}
  {\bibfnamefont {F.}~\bibnamefont {Shi}}, \bibinfo {author} {\bibfnamefont
  {Z.-Y.}\ \bibnamefont {Li}}, \ and\ \bibinfo {author} {\bibfnamefont {C.-W.}\
  \bibnamefont {Qiu}},\ }\bibfield  {title} {\enquote {\bibinfo {title}
  {{One-way valley-robust transport in edge-tailored photonic crystals}},}\
  }\href@noop {} {\bibfield  {journal} {\bibinfo  {journal} {Phys. Rev. Lett.}\
  }\textbf {\bibinfo {volume} {134}},\ \bibinfo {pages} {203803} (\bibinfo
  {year} {2025})}\BibitemShut {NoStop}%
\bibitem [{\citenamefont {Wang}\ \emph {et~al.}(2025)\citenamefont {Wang},
  \citenamefont {Shen}, \citenamefont {Tan}, \citenamefont {Chen},\ and\
  \citenamefont {Singh}}]{ref40}%
  \BibitemOpen
  \bibfield  {author} {\bibinfo {author} {\bibfnamefont {W.}~\bibnamefont
  {Wang}}, \bibinfo {author} {\bibfnamefont {Z.}~\bibnamefont {Shen}}, \bibinfo
  {author} {\bibfnamefont {Y.~J.}\ \bibnamefont {Tan}}, \bibinfo {author}
  {\bibfnamefont {K.}~\bibnamefont {Chen}}, \ and\ \bibinfo {author}
  {\bibfnamefont {R.}~\bibnamefont {Singh}},\ }\bibfield  {title} {\enquote
  {\bibinfo {title} {{On-chip topological edge state cavities}},}\ }\href@noop
  {} {\bibfield  {journal} {\bibinfo  {journal} {Light Sci. Appl.}\ }\textbf
  {\bibinfo {volume} {14}},\ \bibinfo {pages} {330} (\bibinfo {year}
  {2025})}\BibitemShut {NoStop}%
\bibitem [{\citenamefont {Li}\ \emph {et~al.}(2025)\citenamefont {Li} \emph
  {et~al.}}]{ref41}%
  \BibitemOpen
  \bibfield  {author} {\bibinfo {author} {\bibfnamefont {Z.}~\bibnamefont {Li}}
  \emph {et~al.},\ }\bibfield  {title} {\enquote {\bibinfo {title}
  {{Symmetry-related large-area corner mode with a tunable mode area and stable
  frequency}},}\ }\href@noop {} {\bibfield  {journal} {\bibinfo  {journal}
  {Phys. Rev. Lett.}\ }\textbf {\bibinfo {volume} {134}},\ \bibinfo {pages}
  {116607} (\bibinfo {year} {2025})}\BibitemShut {NoStop}%
\bibitem [{\citenamefont {Contractor}\ \emph {et~al.}(2022)\citenamefont
  {Contractor}, \citenamefont {Noh}, \citenamefont {Redjem}, \citenamefont
  {Qarony}, \citenamefont {Martin}, \citenamefont {Dhuey}, \citenamefont
  {Schwartzberg},\ and\ \citenamefont {Kanté}}]{ref42}%
  \BibitemOpen
  \bibfield  {author} {\bibinfo {author} {\bibfnamefont {R.}~\bibnamefont
  {Contractor}}, \bibinfo {author} {\bibfnamefont {W.}~\bibnamefont {Noh}},
  \bibinfo {author} {\bibfnamefont {W.}~\bibnamefont {Redjem}}, \bibinfo
  {author} {\bibfnamefont {W.}~\bibnamefont {Qarony}}, \bibinfo {author}
  {\bibfnamefont {E.}~\bibnamefont {Martin}}, \bibinfo {author} {\bibfnamefont
  {S.}~\bibnamefont {Dhuey}}, \bibinfo {author} {\bibfnamefont
  {A.}~\bibnamefont {Schwartzberg}}, \ and\ \bibinfo {author} {\bibfnamefont
  {B.}~\bibnamefont {Kanté}},\ }\bibfield  {title} {\enquote {\bibinfo {title}
  {{Scalable single-mode surface-emitting laser via open-Dirac
  singularities}},}\ }\href@noop {} {\bibfield  {journal} {\bibinfo  {journal}
  {Nature}\ }\textbf {\bibinfo {volume} {608}},\ \bibinfo {pages} {692}
  (\bibinfo {year} {2022})}\BibitemShut {NoStop}%
\bibitem [{\citenamefont {Gao}\ \emph {et~al.}(2020)\citenamefont {Gao},
  \citenamefont {Yang}, \citenamefont {Lin}, \citenamefont {Zhang},
  \citenamefont {Li}, \citenamefont {Bo}, \citenamefont {Wang},\ and\
  \citenamefont {Lu}}]{ref43}%
  \BibitemOpen
  \bibfield  {author} {\bibinfo {author} {\bibfnamefont {X.}~\bibnamefont
  {Gao}}, \bibinfo {author} {\bibfnamefont {L.}~\bibnamefont {Yang}}, \bibinfo
  {author} {\bibfnamefont {H.}~\bibnamefont {Lin}}, \bibinfo {author}
  {\bibfnamefont {L.}~\bibnamefont {Zhang}}, \bibinfo {author} {\bibfnamefont
  {J.}~\bibnamefont {Li}}, \bibinfo {author} {\bibfnamefont {F.}~\bibnamefont
  {Bo}}, \bibinfo {author} {\bibfnamefont {Z.}~\bibnamefont {Wang}}, \ and\
  \bibinfo {author} {\bibfnamefont {L.}~\bibnamefont {Lu}},\ }\bibfield
  {title} {\enquote {\bibinfo {title} {{Dirac-vortex topological cavities}},}\
  }\href@noop {} {\bibfield  {journal} {\bibinfo  {journal} {Nat.
  Nanotechnol.}\ }\textbf {\bibinfo {volume} {15}},\ \bibinfo {pages} {1012}
  (\bibinfo {year} {2020})}\BibitemShut {NoStop}%
\bibitem [{\citenamefont {Cui}\ \emph {et~al.}(2025)\citenamefont {Cui} \emph
  {et~al.}}]{ref44}%
  \BibitemOpen
  \bibfield  {author} {\bibinfo {author} {\bibfnamefont {J.}~\bibnamefont
  {Cui}} \emph {et~al.},\ }\bibfield  {title} {\enquote {\bibinfo {title}
  {{Ultracompact multibound-state-assisted flat-band lasers}},}\ }\href@noop {}
  {\bibfield  {journal} {\bibinfo  {journal} {Nat. Photon.}\ }\textbf {\bibinfo
  {volume} {19}},\ \bibinfo {pages} {643} (\bibinfo {year} {2025})}\BibitemShut
  {NoStop}%
\bibitem [{\citenamefont {Chen}\ \emph {et~al.}(2023)\citenamefont {Chen} \emph
  {et~al.}}]{ref45}%
  \BibitemOpen
  \bibfield  {author} {\bibinfo {author} {\bibfnamefont {K.}~\bibnamefont
  {Chen}} \emph {et~al.},\ }\bibfield  {title} {\enquote {\bibinfo {title}
  {{Photonic Dirac cavities with spatially varying mass term}},}\ }\href@noop
  {} {\bibfield  {journal} {\bibinfo  {journal} {Sci. Adv.}\ }\textbf {\bibinfo
  {volume} {9}},\ \bibinfo {pages} {eabq4243} (\bibinfo {year}
  {2023})}\BibitemShut {NoStop}%
\bibitem [{\citenamefont {Lee}\ \emph {et~al.}(2022)\citenamefont {Lee},
  \citenamefont {Yoon}, \citenamefont {Song},\ and\ \citenamefont
  {Yoon}}]{ref46}%
  \BibitemOpen
  \bibfield  {author} {\bibinfo {author} {\bibfnamefont {K.~Y.}\ \bibnamefont
  {Lee}}, \bibinfo {author} {\bibfnamefont {S.}~\bibnamefont {Yoon}}, \bibinfo
  {author} {\bibfnamefont {S.~H.}\ \bibnamefont {Song}}, \ and\ \bibinfo
  {author} {\bibfnamefont {J.~W.}\ \bibnamefont {Yoon}},\ }\bibfield  {title}
  {\enquote {\bibinfo {title} {{Topological beaming of light}},}\ }\href@noop
  {} {\bibfield  {journal} {\bibinfo  {journal} {Sci. Adv.}\ }\textbf {\bibinfo
  {volume} {8}},\ \bibinfo {pages} {eadd8349} (\bibinfo {year}
  {2022})}\BibitemShut {NoStop}%
\bibitem [{\citenamefont {Ma}\ \emph {et~al.}(2019)\citenamefont {Ma},
  \citenamefont {Xi},\ and\ \citenamefont {Sun}}]{ref47}%
  \BibitemOpen
  \bibfield  {author} {\bibinfo {author} {\bibfnamefont {J.}~\bibnamefont
  {Ma}}, \bibinfo {author} {\bibfnamefont {X.}~\bibnamefont {Xi}}, \ and\
  \bibinfo {author} {\bibfnamefont {X.}~\bibnamefont {Sun}},\ }\bibfield
  {title} {\enquote {\bibinfo {title} {{Topological Photonic Integrated
  Circuits Based on Valley Kink States}},}\ }\href@noop {} {\bibfield
  {journal} {\bibinfo  {journal} {Laser \& Photonics Rev.}\ }\textbf {\bibinfo
  {volume} {13}},\ \bibinfo {pages} {1900087} (\bibinfo {year}
  {2019})}\BibitemShut {NoStop}%
\bibitem [{\citenamefont {Zhong}\ \emph {et~al.}(2020)\citenamefont {Zhong},
  \citenamefont {Li}, \citenamefont {Song}, \citenamefont {Kartashov},
  \citenamefont {Zhang}, \citenamefont {Zhang},\ and\ \citenamefont
  {Chen}}]{ref48}%
  \BibitemOpen
  \bibfield  {author} {\bibinfo {author} {\bibfnamefont {H.}~\bibnamefont
  {Zhong}}, \bibinfo {author} {\bibfnamefont {Y.}~\bibnamefont {Li}}, \bibinfo
  {author} {\bibfnamefont {D.}~\bibnamefont {Song}}, \bibinfo {author}
  {\bibfnamefont {Y.~V.}\ \bibnamefont {Kartashov}}, \bibinfo {author}
  {\bibfnamefont {Y.}~\bibnamefont {Zhang}}, \bibinfo {author} {\bibfnamefont
  {Y.}~\bibnamefont {Zhang}}, \ and\ \bibinfo {author} {\bibfnamefont
  {Z.}~\bibnamefont {Chen}},\ }\bibfield  {title} {\enquote {\bibinfo {title}
  {{Topological Valley Hall Edge State Lasing}},}\ }\href@noop {} {\bibfield
  {journal} {\bibinfo  {journal} {Laser \& Photonics Rev.}\ }\textbf {\bibinfo
  {volume} {14}},\ \bibinfo {pages} {2000001} (\bibinfo {year}
  {2020})}\BibitemShut {NoStop}%
\bibitem [{\citenamefont {Kumar}\ \emph {et~al.}(2022)\citenamefont {Kumar},
  \citenamefont {Gupta}, \citenamefont {Pitchappa}, \citenamefont {Tan},
  \citenamefont {Chattopadhyay}, \citenamefont {Ducournau}, \citenamefont
  {Wang}, \citenamefont {Chong},\ and\ \citenamefont {Singh}}]{ref49}%
  \BibitemOpen
  \bibfield  {author} {\bibinfo {author} {\bibfnamefont {A.}~\bibnamefont
  {Kumar}}, \bibinfo {author} {\bibfnamefont {M.}~\bibnamefont {Gupta}},
  \bibinfo {author} {\bibfnamefont {P.}~\bibnamefont {Pitchappa}}, \bibinfo
  {author} {\bibfnamefont {T.~C.}\ \bibnamefont {Tan}}, \bibinfo {author}
  {\bibfnamefont {U.}~\bibnamefont {Chattopadhyay}}, \bibinfo {author}
  {\bibfnamefont {G.}~\bibnamefont {Ducournau}}, \bibinfo {author}
  {\bibfnamefont {N.}~\bibnamefont {Wang}}, \bibinfo {author} {\bibfnamefont
  {Y.}~\bibnamefont {Chong}}, \ and\ \bibinfo {author} {\bibfnamefont
  {R.}~\bibnamefont {Singh}},\ }\bibfield  {title} {\enquote {\bibinfo {title}
  {{Active Ultrahigh-Q (0.2 × 106) THz Topological Cavities on a Chip}},}\
  }\href@noop {} {\bibfield  {journal} {\bibinfo  {journal} {Adv. Mater.}\
  }\textbf {\bibinfo {volume} {34}},\ \bibinfo {pages} {2202370} (\bibinfo
  {year} {2022})}\BibitemShut {NoStop}%
\end{thebibliography}%

\end{document}